\documentclass[conference]{IEEEtran}
\IEEEoverridecommandlockouts

\usepackage{cite}
\usepackage{amsmath,amssymb,amsfonts}
\usepackage{graphicx}
\usepackage{textcomp}
\usepackage{xcolor}
\usepackage{booktabs}
\usepackage{multirow}
\usepackage{array}
\usepackage{url}
\usepackage{tikz}
\usetikzlibrary{arrows.meta,positioning,calc}

\def\BibTeX{{\rm B\kern-.05em{\sc i\kern-.025em b}\kern-.08em
T\kern-.1667em\lower.7ex\hbox{E}\kern-.125emX}}

\begin{document}

\title{Federated QoS Forecasting for QoS-Critical Offline RAN Slice Scheduling}

\author{
\IEEEauthorblockN{
Peyman~Eftekhari\IEEEauthorrefmark{1},
Seyyed~Kasra~Mortazavi\IEEEauthorrefmark{2},
Reza~Farahani\IEEEauthorrefmark{3},\\
Robert~Legenstein\IEEEauthorrefmark{4},
Martin~Gebser\IEEEauthorrefmark{1},
and Kyandoghere~Kyamakya\IEEEauthorrefmark{2}
}

\IEEEauthorblockA{\IEEEauthorrefmark{1}
Institute of Artificial Intelligence and Cybersecurity,
University of Klagenfurt, Klagenfurt, Austria\\
Email: peyman.eftekhari@aau.at}

\IEEEauthorblockA{\IEEEauthorrefmark{2}
Institute of Smart Systems Technologies,
University of Klagenfurt, Klagenfurt, Austria\\
Email: seyyedkasmor@edu.aau.at}

\IEEEauthorblockA{\IEEEauthorrefmark{3}
Institute of Information Systems Engineering,
Distributed Systems Group, TU Wien, Vienna, Austria}

\IEEEauthorblockA{\IEEEauthorrefmark{4}
Institute of Machine Learning and Neural Computation,
Graz University of Technology, Graz, Austria}

\thanks{Peyman Eftekhari and Seyyed Kasra Mortazavi contributed equally to this work.}
\thanks{Corresponding authors: Peyman Eftekhari and Seyyed Kasra Mortazavi.}
\thanks{ORCID iDs: Peyman Eftekhari, 0009-0007-4198-392X;
Seyyed Kasra Mortazavi, 0000-0001-9325-5130;
Reza Farahani, 0000-0002-2376-5802;
Robert Legenstein, 0000-0002-8724-5507;
Martin Gebser, 0000-0002-8010-4752;
Kyandoghere Kyamakya, 0000-0003-0773-9476.}
}

\maketitle

\begin{abstract}
Radio access network (RAN) slicing must preserve quality of service (QoS) under time-varying traffic and noisy telemetry, while online trial-and-error control can be unsafe. We study whether next-step QoS forecasting can provide useful advance information for conservative scheduling when telemetry is distributed across RAN clusters. The framework first trains a cluster-level federated PatchTST forecaster without pooling raw client telemetry. Its next-step QoS estimate is then attached to the current network state and used by an offline reinforcement learning (RL) scheduler trained from logged transitions.

We evaluate RL-only, RollingMean, FedPatchTST, risk-aware, and forecast-gap-weighted variants under matched-policy evaluation. QoS normalization statistics are estimated only from chronological training data and fixed for held-out records. FedPatchTST reduces overall mean absolute error (MAE) from 0.035597 for RollingMean to 0.031527. Scheduling is repeated with five RL training seeds while the data split, sampled rows, and hyperparameters remain fixed. Global matched-policy reward differences remain small. In the training-defined low-QoS region, A3 reaches $0.014198\pm0.000403$, compared with $0.013856\pm0.000584$ for A0, with positive paired gain in three of five seeds. A1 is the most seed-consistent critical-state variant, with positive gain in all five runs. The reported rewards use the engineered next-step QoS score and do not represent standardized service-level agreement (SLA) gains. Since the forecast target is the same scalar later used as reward, we interpret the forecast as a temporally aligned risk signal for conservative offline scheduling.
\end{abstract}

\begin{IEEEkeywords}
RAN slicing, O-RAN, federated learning, PatchTST, time-series forecasting, offline reinforcement learning, conservative Q-learning, forecast-gap risk weighting, QoS optimization
\end{IEEEkeywords}

\section{Introduction}

Radio access network slicing allows heterogeneous services to share the same infrastructure while requiring different QoS levels. Enhanced mobile broadband, ultra-reliable low-latency communication, and massive machine-type communication create different throughput, latency, reliability, and resource-allocation needs. Scheduling must therefore react to changing traffic and radio conditions before poor decisions translate into service degradation.

This requirement is difficult in Open Radio Access Network (O-RAN) systems. The near-real-time RAN Intelligent Controller provides programmable control, but its decisions still rely on noisy and delayed telemetry that can be distributed across sites. Federated learning (FL) is useful in this setting because a shared forecasting model can be trained through model aggregation while raw client telemetry remains local. Reinforcement learning (RL) addresses the scheduling decision, yet online exploration can expose the network to harmful actions. We therefore use offline RL, where the scheduler learns from logged state--action--reward transitions without interacting with the live network during training.

Learning-based RAN slicing and O-RAN control have already been studied with deep RL \cite{cai2024drl,dai2025oran,raftopoulos2024drl,mhatre2025qos}. Federated learning has also been used for network slicing, traffic forecasting, and distributed policy learning \cite{phyu2023multislice,perifanis2023federated,ming2024fedrl,ou2023twotier,abouaomar2023feddrl}, while recent O-RAN platforms support more realistic slicing experiments \cite{bonati2024twinning,cheng2024oranslice}. Four gaps motivate our study. Forecasting and scheduling are often evaluated separately, so a lower prediction error does not establish a control benefit. Online RL assumptions remain difficult for QoS-critical operation. Average reward can hide behavior in low-QoS states. Federated forecasting also needs baselines that separate model architecture, parameter aggregation, and centralized access to training telemetry.

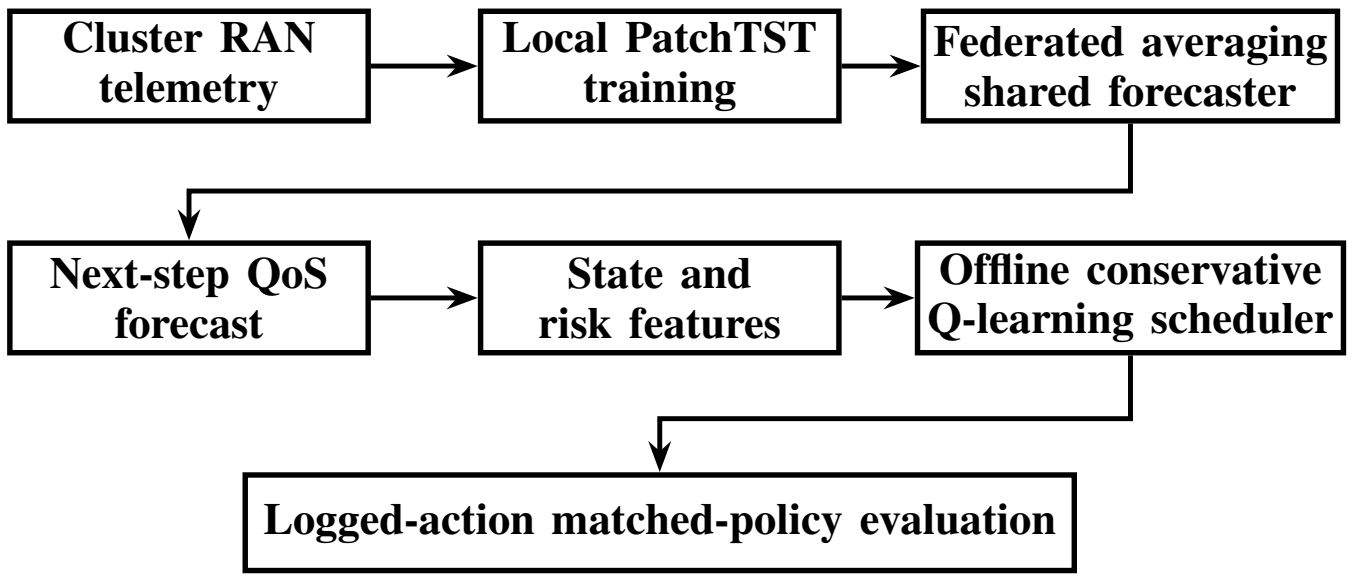
\begin{figure}[t]
\centering
\resizebox{\columnwidth}{!}{%
\begin{tikzpicture}[
    box/.style={
        draw=black,
        line width=1.1pt,
        rectangle,
        minimum width=2.55cm,
        minimum height=0.78cm,
        align=center,
        inner sep=2pt,
        font=\rmfamily\bfseries\small
    },
    evalbox/.style={
        draw=black,
        line width=1.1pt,
        rectangle,
        minimum width=5.9cm,
        minimum height=0.68cm,
        align=center,
        inner sep=2pt,
        font=\rmfamily\bfseries\small
    },
    arrow/.style={
        -{Stealth[length=2.2mm,width=1.6mm]},
        line width=1.0pt
    }
]

\node[box] (telemetry) at (0,0) {Cluster RAN\\telemetry};
\node[box] (local) at (3.35,0) {Local PatchTST\\training};
\node[box] (fedavg) at (6.70,0) {Federated averaging\\shared forecaster};

\node[box] (forecast) at (0,-1.65) {Next-step QoS\\forecast};
\node[box] (risk) at (3.35,-1.65) {State and\\risk features};
\node[box] (cql) at (6.70,-1.65) {Offline conservative\\Q-learning scheduler};

\node[evalbox] (eval) at (3.35,-3.25)
{Logged-action matched-policy evaluation};

\draw[arrow] (telemetry.east) -- (local.west);
\draw[arrow] (local.east) -- (fedavg.west);
\draw[arrow] (forecast.east) -- (risk.west);
\draw[arrow] (risk.east) -- (cql.west);

\draw[arrow]
(fedavg.south) -- ++(0,-0.48)
-| (forecast.north);

\draw[arrow]
(cql.south) -- ++(0,-0.45)
-| (eval.north);

\end{tikzpicture}%
}
\caption{Federated forecasting-to-control pipeline. Cluster telemetry remains local during federated PatchTST training. The aligned next-step QoS forecast forms the forecast and risk features used by the centrally trained offline conservative Q-learning scheduler, which is assessed by logged-action matched-policy evaluation.}
\label{fig:framework}
\end{figure}

We connect these points in a forecasting-to-control pipeline. Cluster clients train FedPatchTST to predict the next-step engineered QoS score from past telemetry. The aligned forecast is then added to the scheduler state and used by a centralized conservative offline neural Q-function trained with Bellman targets. Since the forecast predicts the same QoS scalar later used as reward, we test whether the scheduling effect depends on temporal alignment through the forecast-shuffle audit in Section~\ref{subsec:audit}. We also evaluate a forecast-gap weighting ablation that gives more sampling emphasis to training-defined low-QoS states and larger forecast deviations. Fig.~\ref{fig:framework} summarizes the information flow between the federated forecasting and offline scheduling stages.

\subsection{Research Questions}

\textbf{RQ1:} How does cluster-level FedPatchTST compare with RollingMean, independently trained local PatchTST models, and a centralized PatchTST reference under next-step forecasting evaluation?

\textbf{RQ2:} Does federated QoS forecasting provide predictive information that improves conservative logged-action scheduling evidence in dataset-critical low-QoS states?

\textbf{RQ3:} To what extent do forecast-derived risk features affect matched-policy reward in low-QoS states compared with normal operating conditions?

\textbf{RQ4:} Does forecast-gap risk weighting add value beyond explicit forecast-risk features?

\subsection{Contributions}

\begin{itemize}
\item We build a next-step aligned federated forecasting-to-control pipeline in which FedPatchTST predicts the engineered QoS score later used as the scheduling reward from past telemetry windows; the forecast is treated only as a risk signal, not as independent access to the realized future reward.
\item We evaluate a conservative offline neural Q-function scheduler for logged RAN slice scheduling using next-state transitions and compare it with a conservative contextual-bandit control that removes the Bellman continuation term.
\item We compare FedPatchTST with RollingMean, independently trained local PatchTST models, and a centralized PatchTST reference. The local-only models obtain slightly lower forecasting error than FedPatchTST, while centralized training on pooled telemetry gives the lowest error on its valid 40-step evaluation windows.
\item Under training-only QoS normalization and trajectory-wise chronological splitting, the five-seed scheduling audit shows that A3 has a higher mean critical matched reward than A0, with positive paired gain in three of five seeds. A1 is the most seed-consistent critical-state variant, while global reward changes remain small.
\end{itemize}

\section{Related Work}

Deep RL has been used for adaptive RAN slicing under several control objectives. Cai et al.~\cite{cai2024drl} studied online resource allocation, Dai et al.~\cite{dai2025oran} considered SLA-aware O-RAN slicing, Raftopoulos et al.~\cite{raftopoulos2024drl} addressed latency-aware slicing with time-varying SLAs, Mhatre et al.~\cite{mhatre2025qos} investigated QoS-aware allocation in beyond-5G O-RAN, and Mortazavi et al.~\cite{mortazavi2026mappo} examined multi-agent PPO for QoS-aware 5G RAN orchestration in an intelligent transportation setting. These studies establish the relevance of learned control, although many rely on simulation, online interaction, or controlled experimentation. Our scheduler is trained from logged telemetry and does not assume counterfactual rewards for actions that were not taken.

Federated methods address a different part of the problem. Phyu et al.~\cite{phyu2023multislice} studied privacy-aware multi-slice traffic forecasting, and Perifanis et al.~\cite{perifanis2023federated} considered federated base-station traffic forecasting. Ming et al.~\cite{ming2024fedrl}, Ou et al.~\cite{ou2023twotier}, and Abouaomar et al.~\cite{abouaomar2023feddrl} examined federated or distributed RL for slice control. Time-series models such as Informer, Temporal Fusion Transformers, FEDformer, and PatchTST provide strong forecasting references~\cite{zhou2021informer,lim2021tft,zhou2022fedformer,nie2023patchtst}. In our evaluation, local-only PatchTST separates the forecasting architecture from parameter aggregation, while centralized PatchTST measures the accuracy available when training telemetry is pooled. These comparisons are made before the federated forecast is attached to the scheduler state.

The control stage follows offline RL because arbitrary actions cannot be queried safely from a logged dataset. Conservative Q-learning reduces overestimation for weakly supported actions by penalizing their learned values~\cite{kumar2020cql}. This property matches our setting, where the policy re-ranks observed scheduling modes and is evaluated only where its selected action matches the logged action.

\section{System Model and Problem Formulation}

We consider logged RAN slicing telemetry across clusters, slicing configurations, and scheduling policies. Each observation contains downlink bitrate, uplink bitrate, downlink BLER, uplink BLER, uplink buffer occupancy, an engineered QoS score, and the logged scheduling action. The QoS score is a normalized scalar constructed from throughput, BLER, and uplink-buffer pressure. For each raw record, we compute
\begin{equation}
\begin{aligned}
q_t ={}&
0.45\,\bar{x}_t^{dl}
+0.15\,\bar{x}_t^{ul}
-0.20\cdot\frac{b_t^{dl}}{100} \\
&-0.15\cdot\frac{b_t^{ul}}{100}
-0.05\,\bar{u}_t^{buff},
\end{aligned}
\label{eq:qos_score}
\end{equation}
where
\begin{equation}
\bar{x}_t^{dl}=\mathrm{clip}\!\left(\frac{x_t^{dl}}{Q_{0.99}^{tr}(x^{dl})},0,1\right),\quad
\bar{x}_t^{ul}=\mathrm{clip}\!\left(\frac{x_t^{ul}}{Q_{0.99}^{tr}(x^{ul})},0,1\right),
\end{equation}
and
\begin{equation}
\bar{u}_t^{buff}=\mathrm{clip}\!\left(\frac{u_t^{buff}}{Q_{0.99}^{tr}(u^{buff})},0,1\right).
\end{equation}
Here, $Q_{0.99}^{tr}(\cdot)$ denotes the 99th percentile estimated from the chronological training partition only. The resulting constants are fixed before held-out evaluation and reused for validation and test records. The coefficients in \eqref{eq:qos_score} are fixed heuristic importance weights. Higher scores correspond to stronger throughput and lower BLER or buffer pressure. Slice-level QoS is obtained by averaging the per-record score within each cluster--slicing--scheduling--time group.

The scheduler chooses between two discrete scheduling actions observed in the logged dataset. These actions are logged scheduling configurations provided by the dataset; the objective is logged-action re-ranking rather than continuous physical resource block control. We preserve the logged action identifiers because offline evaluation must remain aligned with the original logging policy. Thus, the learned policy should be interpreted as conservative re-ranking among observed scheduler modes rather than as a full PRB-level resource-allocation controller. At time $t$, the state is $s_t$, the action is $a_t\in\{0,1\}$, and the reward is the next-step engineered QoS score:
\begin{equation}
r_t=q_{t+1}.
\end{equation}
Thus, the reward used by the offline scheduler is not throughput, latency, or a standardized SLA metric by itself. It is the one-step-ahead value of the composite QoS indicator in \eqref{eq:qos_score}, where larger values denote better slice conditions after the scheduling decision.
The transition dataset is
\begin{equation}
\mathcal{D}=\{(s_t,a_t,r_t,s_{t+1})\}_{t=1}^{N}.
\end{equation}

The base state is
\begin{equation}
s_t^{base}=[x_t^{dl},x_t^{ul},b_t^{dl},b_t^{ul},q_t],
\end{equation}
where $x_t^{dl}$ and $x_t^{ul}$ are downlink and uplink bitrate, $b_t^{dl}$ and $b_t^{ul}$ are BLER values, and $q_t$ is the aggregated slice-level QoS score. The uplink-buffer term is used in the QoS-score construction in \eqref{eq:qos_score}, but is not separately included in the final compact RL state.

A forecast-aware state augments the base state with the next-step aligned forecast:
\begin{equation}
s_t^{forecast}=[s_t^{base},\hat{q}_{t+1}].
\end{equation}
The forecast is computed only from past telemetry windows and is available before action selection; it is therefore a predictive risk signal rather than direct access to the realized future reward. Because it predicts the same next-step QoS variable used as reward and later helps define the critical region, we do not interpret it as an independent long-horizon planning signal. The key question is narrower: whether a past-window forecast provides temporally aligned risk information that improves conservative logged-action scheduling in low-QoS states. A forecast-shuffle audit in Section~\ref{subsec:audit} therefore tests whether the gain depends on temporal alignment rather than feature dimensionality alone.

The risk-aware state additionally uses
\begin{equation}
g_t=\hat{q}_{t+1}-q_t,\qquad
e_t=|\hat{q}_{t+1}-q_t|,\qquad
d_t=\mathbb{I}(\hat{q}_{t+1}<q_t),
\label{eq:risk_features}
\end{equation}
where $g_t$ captures the signed predicted QoS change, $e_t$ captures forecast deviation magnitude, and $d_t$ marks predicted QoS degradation.

\section{Proposed Method}

\subsection{Next-Step Aligned Federated QoS Forecasting}

Each cluster is treated as one federated forecasting client. For client $k$, a temporal window of length $W$ is
\begin{equation}
X_t^k=[z_{t-W}^k,\ldots,z_{t-1}^k],
\end{equation}
where $z_t^k$ contains traffic, BLER, and QoS features. The PatchTST model predicts next-step QoS:
\begin{equation}
\hat{q}_{t+1}^k=f_{\theta}(X_t^k).
\end{equation}
Local client models are aggregated by FedAvg over the sampled local optimization sets using the original federated averaging formulation~\cite{mcmahan2017fedavg}, with related RAN forecasting and slicing studies providing domain-specific precedents~\cite{phyu2023multislice,perifanis2023federated,ou2023twotier,abouaomar2023feddrl}:
\begin{equation}
\theta^{global}
=
\frac{\sum_{k=1}^{K} n_k \theta_k}
{\sum_{k=1}^{K} n_k},
\end{equation}
where $n_k$ denotes the number of sampled local training windows used for client $k$ in a federated round. In the main three-client experiment, each client contributes 200{,}000 sampled training windows. The resulting weights are therefore equal, so the implemented arithmetic mean is equivalent to the sample-weighted expression above for these optimization sets. Since the main experiment contains three cluster-level clients, the result is best interpreted as cluster-level federated forecasting, not large-scale cross-device federated learning. Client heterogeneity in sample size, mean QoS, and action distribution is summarized in Table~\ref{tab:cluster_heterogeneity}; the 15-client cluster--slice partition is evaluated in Table~\ref{tab:fed15_convergence}. With 103{,}361 trainable parameters, one float32 PatchTST model update is approximately 0.41 MB; with three cluster clients, one upload--download aggregation round costs approximately 2.48 MB, excluding protocol overhead. The federated design avoids pooling raw telemetry during forecasting-model training, but does not claim formal privacy guarantees such as differential privacy or secure aggregation. For the aggregation ablation, we train one local-only PatchTST model for each cluster. These models use the same five forecasting features, 40-step input window, PatchTST architecture, train-only scaling procedure, and chronological trajectory split as the federated model, while parameter exchange and FedAvg aggregation are removed. We also train one centralized PatchTST reference on the pooled training portions of all trajectories. It uses the same five forecasting features, 40-step window, and 103{,}361-parameter architecture, with a StandardScaler fitted only on the pooled training rows. The local-only comparison isolates the effect of parameter aggregation, while the centralized reference measures forecasting accuracy when raw training telemetry is pooled.

\subsection{Conservative Offline Neural Q-Function Scheduler}

For each variant, a neural Q-function estimates $Q_\theta(s,a)$ for the two logged scheduler actions. The offline objective follows the value-based conservative Q-learning formulation \cite{kumar2020cql}, while recent RAN slicing studies motivate deep RL for adaptive slice control \cite{cai2024drl,dai2025oran,raftopoulos2024drl,mhatre2025qos}. Consistent with this offline Q-learning setup, the implementation uses a target network and Bellman backup:
\begin{equation}
y_t=r_t+\gamma(1-d_t^{term})\max_{a'}Q_{\bar{\theta}}(s_{t+1},a'),
\end{equation}
where $d_t^{term}=1$ marks the final sample of a cluster--slicing--scheduling trajectory and $d_t^{term}=0$ otherwise. The Bellman loss is
\begin{equation}
\mathcal{L}_{B}=\mathbb{E}_{\mathcal{D}}\left[(Q_\theta(s_t,a_t)-y_t)^2\right].
\end{equation}
The conservative penalty is
\begin{equation}
\mathcal{L}_{C}=\mathbb{E}_{s_t\sim\mathcal{D}}\left[
\log\sum_{a'}\exp Q_\theta(s_t,a')-Q_\theta(s_t,a_t)
\right].
\end{equation}
The full loss is
\begin{equation}
\mathcal{L}=\mathcal{L}_{B}+\alpha\mathcal{L}_{C}.
\end{equation}
This Bellman-target formulation uses ordered transitions and discounted next-state values while discouraging overestimated values for actions that are weakly supported by logged data. Since the immediate reward is next-step QoS, we also evaluate a conservative contextual-bandit control to isolate the contribution of Bellman propagation. For this control, the regression target is replaced by $\tilde{y}_t=r_t$, while the state, action space, Q-network, conservative penalty, optimizer, sampled rows, training seeds, and matched-policy evaluation are kept unchanged. Thus, the comparison changes only the continuation term $\gamma(1-d_t^{term})\max_{a'}Q_{\bar{\theta}}(s_{t+1},a')$. The RL stage is trained centrally on logged transition samples after the federated forecasting stage has produced aligned forecast features; federating the RL optimizer itself is outside the scope of this conference version.

\subsection{Forecast-Gap Risk Weighting}

To test whether additional risk emphasis helps QoS-critical learning, A4 reuses the A3 state and changes only the training-sample weighting. The absolute forecast gap is
\begin{equation}
e_t=\left|\hat{q}_{t+1}-q_t\right|.
\end{equation}
This quantity is already part of the A3 risk representation in \eqref{eq:risk_features}. A4 uses it to define the sampling weight
\begin{equation}
w_t=1+\lambda\mathbb{I}(q_t\le Q_{25})+
\mathrm{clip}\left(\frac{e_t}{Q_{0.95}^{tr}(e)},0,c\right).
\end{equation}
Here, $Q_{25}$ is the 25th percentile of training QoS, and $Q_{0.95}^{tr}(e)$ is the 95th percentile of the absolute forecast gap computed from the training sample. The reference A4 configuration uses $\lambda=2$ and $c=2$. The first added term controls the extra sampling emphasis on training-defined low-QoS states, while $c$ limits the contribution of large forecast gaps. This weighting remains a heuristic risk-prioritization rule and is not interpreted as a causal effect estimate.

\subsection{Evaluated Variants}

\begin{itemize}
\item \textbf{A0}: Conservative neural Q-function with base state only.
\item \textbf{A1}: Conservative neural Q-function with RollingMean-next forecast.
\item \textbf{A2}: Conservative neural Q-function with FedPatchTST-next forecast.
\item \textbf{A3}: Conservative neural Q-function with FedPatchTST-next and risk features.
\item \textbf{A4}: Forecast-gap risk-weighted A3 variant.
\end{itemize}

\section{Experimental Setup}

We use Open RAN slicing telemetry derived from the commercial traffic twinning dataset of Bonati et al. \cite{bonati2024twinning}, including cluster, slicing, scheduling, traffic, BLER, QoS, and logged scheduler-action fields. The 99th-percentile normalization constants in \eqref{eq:qos_score} are estimated from the chronological training partition only and then fixed for every held-out record. The same corrected QoS scalar is used as the forecasting target, next-step reward, and critical-state criterion. It is a composite internal indicator of slice condition rather than a standardized SLA, latency, or URLLC reliability metric. The next-step aligned dataset contains 2,585,824 samples. Train/test splitting is chronological within each cluster--slicing--scheduling trajectory. The lower-quartile critical threshold is also computed from training data only, giving $Q_{25}=0.000353668$ on the corrected QoS scale.

For offline RL training and evaluation, we sample 500,000 training rows and 250,000 test rows while preserving the logged action space and cluster-level structure. The sampled subsets are drawn after chronological splitting and are used only for computationally tractable offline RL training and evaluation; forecasting summaries, alignment checks, and audit tables are computed from the corresponding next-step aligned data products rather than manually selected favorable intervals.

The CQL penalty was selected before final testing using a chronological validation split. The main A0--A4 comparison fixes $\alpha=0.1$, selected on A3 from $\{0.01,0.1,0.5\}$ by validation critical-state matched reward. To check whether this choice favors A3, we repeat the same sweep independently for every variant. This fairness audit selects $\alpha=0.1$ for A0, A1, and A3, and $\alpha=0.5$ for A2 and A4. The controlled A0--A4 comparison is repeated with five RL training seeds (342--346) using the common $\alpha=0.1$. The per-variant selections are evaluated separately as the CQL-penalty fairness audit. The chronological split, the 500{,}000 training rows, the 250{,}000 test rows, and all RL hyperparameters are identical across seeds. Within each seed, all five variants use the same initialization seed so that method comparisons are paired. The sampling seed is fixed at 342. The reported mean and standard deviation therefore measure training-seed variability under one fixed data sample; they do not measure deployment value or uncertainty across alternative data splits. The forecasting window length $W=40$ and PatchTST patch length/stride of $8/4$ were kept fixed across all forecasting and RL experiments as a compact short-horizon configuration. The local-only PatchTST baseline uses the same forecasting features, window construction, model size, train-only feature scaling, and chronological split as the federated forecaster, but each cluster model is optimized independently and no parameters are aggregated across clients. The centralized PatchTST reference pools only the training partitions, fits one scaler on those pooled training rows, and predicts the same next-step QoS target from 40-step windows. Its reported metrics use 2{,}584{,}654 valid windows because each trajectory requires 40 past observations before a prediction can be formed. The discount factor was fixed to $\gamma=0.95$ to preserve near-future QoS effects over short logged trajectories while still giving the immediate next-step QoS reward the dominant influence. The corrected forecasting experiments use fixed seed 42. Held-out uncertainty is estimated with a paired trajectory bootstrap using 2{,}000 replicates. The resampling unit is the complete cluster--slicing--scheduling trajectory, and trajectories are sampled with replacement while all rows within each selected trajectory are retained. The same bootstrap draw is used for the compared methods, which preserves within-trajectory temporal dependence and gives paired confidence intervals. Training-seed variability is reported separately through the five-seed RL audit. The sequential-versus-bandit control uses the same five RL seeds and fixed data sample; only the Bellman continuation term is removed in the bandit case. Table~\ref{tab:setup} summarizes the experimental configuration used across these experiments.

\begin{table}[htbp]
\caption{Experimental configuration.}
\label{tab:setup}
\centering
\begin{tabular}{ll}
\toprule
\textbf{Item} & \textbf{Setting} \\
\midrule
Federated clients & 3 cluster-level clients \\
FedPatchTST rounds / local epochs & 3 / 2 \\
Patch length / stride & 8 / 4 \\
PatchTST hidden size / heads & 64 / 4 \\
Forecast horizon & one step ahead \\
Forecast window & 40 time steps \\
Forecast optimizer & AdamW, $10^{-3}$, wd $10^{-4}$ \\
Forecast batch size & 512 \\
PatchTST parameters & 103,361 \\
Offline scheduler & Conservative neural Q-function \\
Discount factor $\gamma$ & 0.95 \\
Conservative penalty $\alpha$ & 0.1 (main comparison) \\
RL batch size / epochs & 2048 / 10 \\
Q-function hidden layers & 2 layers, 128 ReLU units \\
Evaluation & matched-policy reward \\
Critical-state threshold & $q_t \le Q_{25}=0.000353668$ \\
Behavioral baseline & Logistic behavioral cloning \\
Forecast / RL training seeds & 42 / five seeds (342--346) \\
\bottomrule
\end{tabular}
\end{table}

\begin{table}[htbp]
\caption{Cluster-level heterogeneity in the next-step aligned dataset.}
\label{tab:cluster_heterogeneity}
\centering
\begin{tabular}{lccc}
\toprule
\textbf{Cluster} & \textbf{Samples} & \textbf{Mean QoS} & \textbf{Action 0} \\
\midrule
cluster\_1 & 746,408 & 0.0522 & 49.2\% \\
cluster\_2 & 969,090 & 0.0462 & 68.0\% \\
cluster\_3 & 870,326 & 0.0378 & 61.6\% \\
\bottomrule
\end{tabular}
\end{table}

Because the dataset does not contain counterfactual rewards for unchosen actions, we use matched-policy evaluation. Match ratio is the fraction of test samples for which the learned action equals the logged action. Matched reward is computed only on this matched subset. This evaluation is conservative and avoids unsupported counterfactual claims, but it is not a direct estimate of live deployment performance or an unbiased off-policy value estimate. Since different learned policies may match different subsets, we also report a matched-subset audit in Section~\ref{subsec:audit}.

\section{Results}

\subsection{Forecasting Results}

Table~\ref{tab:forecasting} compares RollingMean-next and FedPatchTST-next with local-only and centralized PatchTST baselines. RollingMean, FedPatchTST, and local-only PatchTST use the same next-step aligned population of 2{,}585{,}824 samples. The centralized model is evaluated on 2{,}584{,}654 valid 40-step windows because a prediction cannot be formed before the required history is available. The downstream scheduler continues to use the federated forecast.

\begin{table}[htbp]
\caption{Next-step forecasting performance. RollingMean, FedPatchTST, and local-only PatchTST use $N=2{,}585{,}824$ aligned samples; centralized PatchTST uses $N=2{,}584{,}654$ valid 40-step windows.}
\label{tab:forecasting}
\centering
\begin{tabular}{llccc}
\toprule
\textbf{Cluster} & \textbf{Method} & \textbf{MAE} & \textbf{RMSE} & \textbf{Corr.} \\
\midrule
cluster\_1 & RollingMean-next & 0.037456 & 0.054060 & 0.363383 \\
cluster\_1 & FedPatchTST-next & 0.033935 & 0.049633 & 0.608196 \\
cluster\_1 & Local-only PatchTST & 0.029282 & 0.043636 & 0.693827 \\
cluster\_1 & Centralized PatchTST & \textbf{0.017235} & \textbf{0.029608} & \textbf{0.872108} \\
\midrule
cluster\_2 & RollingMean-next & 0.037455 & 0.056524 & 0.442486 \\
cluster\_2 & FedPatchTST-next & 0.032584 & 0.048287 & 0.674898 \\
cluster\_2 & Local-only PatchTST & 0.029869 & 0.042362 & 0.737530 \\
cluster\_2 & Centralized PatchTST & \textbf{0.018486} & \textbf{0.030530} & \textbf{0.880370} \\
\midrule
cluster\_3 & RollingMean-next & 0.031934 & 0.052420 & 0.486735 \\
cluster\_3 & FedPatchTST-next & 0.028284 & 0.042613 & 0.706716 \\
cluster\_3 & Local-only PatchTST & 0.024539 & 0.039132 & 0.768210 \\
cluster\_3 & Centralized PatchTST & \textbf{0.017026} & \textbf{0.028356} & \textbf{0.885310} \\
\midrule
overall & RollingMean-next & 0.035597 & 0.054459 & 0.442240 \\
overall & FedPatchTST-next & 0.031527 & 0.046862 & 0.665109 \\
overall & Local-only PatchTST & 0.027906 & 0.041684 & 0.735277 \\
overall & Centralized PatchTST & \textbf{0.017633} & \textbf{0.029546} & \textbf{0.880627} \\
\bottomrule
\end{tabular}
\end{table}

\begin{figure}[htbp]
\centering
\includegraphics[width=\columnwidth]{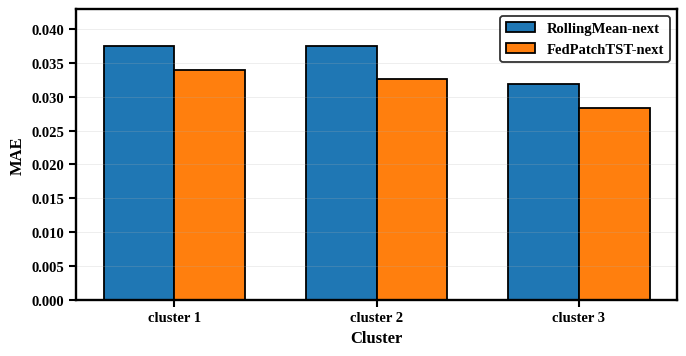}
\caption{Cluster-wise next-step QoS forecasting MAE for RollingMean and FedPatchTST under training-only QoS normalization. Values correspond to the aligned evaluation population in Table~\ref{tab:forecasting}.}
\label{fig:forecast_mae}
\end{figure}

Fig.~\ref{fig:forecast_mae} gives the direct cluster-level comparison between the federated forecaster used downstream and RollingMean. FedPatchTST has lower MAE in all three clusters: 0.033935 versus 0.037456 in cluster~1, 0.032584 versus 0.037455 in cluster~2, and 0.028284 versus 0.031934 in cluster~3. The local-only and centralized PatchTST baselines remain in Table~\ref{tab:forecasting} to separate forecasting architecture, aggregation, and pooled training access. Overall MAE is 0.027906 for local-only PatchTST, 0.031527 for FedPatchTST, and 0.035597 for RollingMean. Centralized PatchTST gives the lowest error, with MAE 0.017633 and correlation 0.880627 on its valid 40-step windows. Thus, the federated model provides one shared forecaster without pooling raw client telemetry during forecasting-model training, at higher forecasting error than the local-only and centralized references.

The corrected point estimates in Table~\ref{tab:forecasting} show that FedPatchTST reduces overall MAE from 0.035597 to 0.031527 relative to RollingMean. Under the paired trajectory bootstrap, the MAE difference, defined as RollingMean minus FedPatchTST, is 0.004070 with a 95\% confidence interval of [0.002575, 0.005944]. The corresponding relative MAE reduction is 11.434\%, with a 95\% confidence interval of [7.917\%, 15.357\%]. Both intervals are obtained from complete-trajectory resampling rather than IID row resampling. Table~\ref{tab:forecast_bootstrap} summarizes the corresponding cluster-wise and overall MAE reductions.

\begin{table}[htbp]
\caption{Corrected FedPatchTST reduction relative to RollingMean after training-only QoS normalization.}
\label{tab:forecast_bootstrap}
\centering
\begin{tabular}{lccc}
\toprule
\textbf{Group} & \textbf{Roll. MAE} & \textbf{Fed. MAE} & \textbf{Reduction} \\
\midrule
cluster\_1 & 0.037456 & 0.033935 & 9.40\% \\
cluster\_2 & 0.037455 & 0.032584 & 13.01\% \\
cluster\_3 & 0.031934 & 0.028284 & 11.43\% \\
overall & 0.035597 & 0.031527 & 11.43\% \\
\bottomrule
\end{tabular}
\end{table}

\subsection{Federated Scalability and Communication Analysis}

The main forecasting-to-scheduling pipeline uses three cluster-level clients because the downstream offline RL evaluation is organized at the cluster level. To test whether the federated component remains meaningful beyond this coarse partition, we additionally evaluate a natural cluster--slice partition with 15 clients. Each client corresponds to one cluster--slicing pair and contains at least 68{,}645 samples.

Table~\ref{tab:fed15_convergence} reports the fixed-seed corrected 15-client FedPatchTST convergence behavior. Most of the improvement occurs during the first two rounds, while later rounds mainly refine RMSE and correlation. Round 4 gives the lowest MAE, and round 5 gives the best RMSE and correlation. The best 15-client MAE, 0.034569, remains above the 0.031527 MAE of the main three-client FedPatchTST model. We therefore use this experiment as a scalability and communication check rather than evidence of improved forecasting accuracy from a finer client partition.

\begin{table}[htbp]
\caption{Fixed-seed corrected 15-client FedPatchTST convergence under the natural cluster--slice partition.}
\label{tab:fed15_convergence}
\centering
\begin{tabular}{ccccc}
\toprule
\textbf{Round} & \textbf{MAE} & \textbf{RMSE} & \textbf{Corr.} & \textbf{Comm. MB} \\
\midrule
1 & 0.043203 & 0.059574 & 0.312071 & 12.40 \\
2 & 0.036359 & 0.051801 & 0.493826 & 24.81 \\
3 & 0.035243 & 0.050260 & 0.550146 & 37.21 \\
4 & \textbf{0.034569} & 0.048828 & 0.593410 & 49.61 \\
5 & 0.034634 & \textbf{0.048063} & \textbf{0.620678} & 62.02 \\
\bottomrule
\end{tabular}
\end{table}

The model-exchange footprint remains modest. With 103{,}361 float32 parameters, one model message is 0.413 MB. Five upload--download rounds require 12.40 MB in the three-client setting and 62.02 MB in the 15-client setting, excluding protocol overhead. On an NVIDIA A10-24C GPU, batch-size-one inference required 1.3318 ms on average, with 1.3639 ms P95 latency. This is not a live near-real-time RIC validation, but it indicates that the forecaster itself is not the dominant computational bottleneck.

\subsection{Global Offline Scheduling Results}

Table~\ref{tab:global} reports the mean and standard deviation of global matched-policy reward over five RL training seeds. The same sampled training and test rows are used for every seed and method. Because the reward is the normalized next-step QoS score, interpretation focuses on paired differences and their stability across seeds rather than on the raw magnitude alone.

\begin{table}[htbp]
\caption{Five-seed global conservative matched-policy results. Values are mean $\pm$ standard deviation across RL training seeds 342--346.}
\label{tab:global}
\centering
\setlength{\tabcolsep}{3.2pt}
\begin{tabular}{lccc}
\toprule
\textbf{Method} & \textbf{Reward} & \textbf{MR} & \textbf{vs. A0} \\
\midrule
A0 RL-only & 0.029851$\pm$0.000650 & 0.602021$\pm$0.035502 & 0.00\% \\
A1 Rolling & \textbf{0.030891$\pm$0.000673} & 0.620436$\pm$0.027566 & \textbf{+3.48\%} \\
A2 FedPatchTST & 0.029192$\pm$0.000188 & 0.630835$\pm$0.009726 & -2.17\% \\
A3 Risk-aware & 0.029525$\pm$0.000344 & \textbf{0.633408$\pm$0.004807} & -1.07\% \\
A4 Gap-weighted & 0.029425$\pm$0.000171 & 0.616763$\pm$0.023817 & -1.39\% \\
\bottomrule
\end{tabular}
\end{table}

\begin{figure}[htbp]

\centering
\includegraphics[width=\columnwidth]{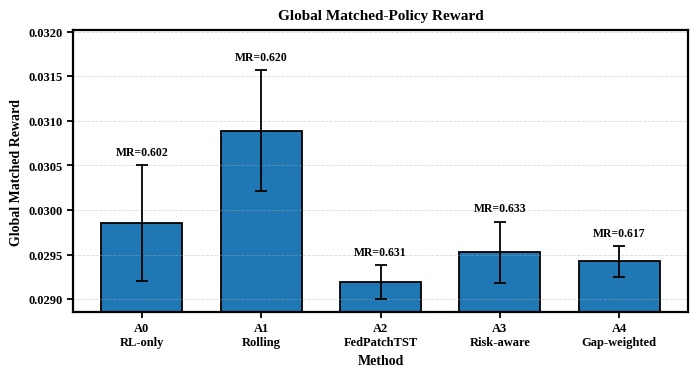}
\caption{Global matched-policy reward across five RL training seeds. Error bars show one standard deviation; MR denotes the mean match ratio.}
\label{fig:global_reward}
\end{figure}

Fig.~\ref{fig:global_reward} visualizes the five-seed means and standard deviations reported in Table~\ref{tab:global}. Across five training seeds, global matched-policy differences remain small. A1 has the highest mean reward, $0.030891\pm0.000673$, and exceeds A0 in all five paired runs. A3 has a mean reward of $0.029525\pm0.000344$ compared with $0.029851\pm0.000650$ for A0, with a positive paired difference in two of five seeds. A2 and A4 also remain below A0 on mean global reward. The trajectory bootstrap gives confidence intervals that cross zero for all global paired reward differences, so the global results do not support a general reward-improvement claim for the forecast-aware variants.

\subsection{QoS-Critical State Results}

The low-QoS analysis uses the lowest training-QoS quartile of the engineered QoS score. This ``critical'' region is a dataset-relative stress region rather than a standardized SLA violation threshold. The quartile threshold is fixed before evaluation. Table~\ref{tab:critical} reports the five-seed matched-policy results in this region.

\begin{table}[htbp]
\caption{Five-seed QoS-critical matched-policy results. Values are mean $\pm$ standard deviation across RL training seeds 342--346.}
\label{tab:critical}
\centering
\setlength{\tabcolsep}{3.2pt}
\begin{tabular}{lccc}
\toprule
\textbf{Method} & \textbf{Reward} & \textbf{MR} & \textbf{vs. A0} \\
\midrule
A0 RL-only & 0.013856$\pm$0.000584 & 0.600192$\pm$0.073025 & 0.00\% \\
A1 Rolling & \textbf{0.014322$\pm$0.000509} & 0.583554$\pm$0.057377 & \textbf{+3.43\%} \\
A2 FedPatchTST & 0.014042$\pm$0.000375 & 0.644065$\pm$0.015186 & +1.52\% \\
A3 Risk-aware & 0.014198$\pm$0.000403 & \textbf{0.645380$\pm$0.001935} & +2.62\% \\
A4 Gap-weighted & 0.013707$\pm$0.000481 & 0.622215$\pm$0.031600 & -0.87\% \\
\bottomrule
\end{tabular}
\end{table}

\begin{figure}[htbp]

\centering
\includegraphics[width=\columnwidth]{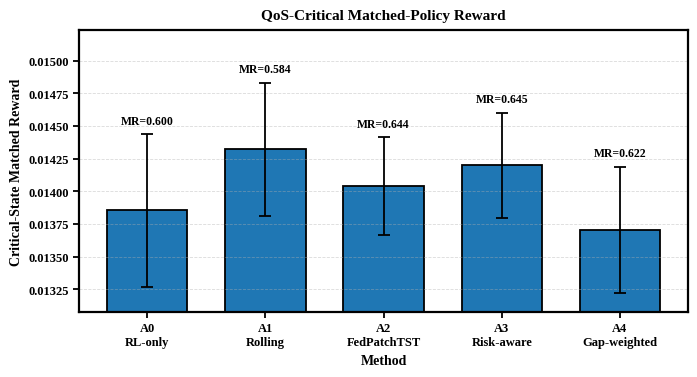}
\caption{QoS-critical matched-policy reward across five RL training seeds. Error bars show one standard deviation; MR denotes the mean match ratio.}
\label{fig:critical_reward}
\end{figure}

Fig.~\ref{fig:critical_reward} visualizes the five-seed QoS-critical means and standard deviations reported in Table~\ref{tab:critical}. The five-seed audit gives a more cautious low-QoS result than a single training run. A3 reaches a mean critical matched reward of $0.014198\pm0.000403$, compared with $0.013856\pm0.000584$ for A0. Its paired gain is positive in three of five seeds, with a mean relative gain of 2.62\%. Under complete-trajectory resampling of the fixed seed-342 test evaluation, the critical A3--A0 reward difference is 0.001018 with a 95\% confidence interval of [-0.000314, 0.003719]. This interval includes zero, so the held-out trajectory bootstrap does not establish a conclusive critical-state reward difference. A1 is the most consistent variant across training seeds and obtains the highest mean critical reward, $0.014322\pm0.000509$. A4 is positive in two of five seeds and its mean critical reward is slightly below A0. These values describe the engineered next-step QoS reward within the training-defined low-QoS quartile and do not represent SLA, latency, or throughput improvement rates.

To examine whether Bellman propagation adds value beyond one-step conservative fitting, we compare sequential CQL with the matched contextual-bandit control for A0 and A3. For A3, sequential training gives a critical-state reward of $0.014198\pm0.000403$, compared with $0.013700\pm0.000462$ for the bandit control, a 3.64\% difference in the mean. The paired sequential-minus-bandit critical difference is $+0.000499\pm0.000708$ and is positive in three of five seeds. Global rewards are $0.029525\pm0.000344$ and $0.029611\pm0.000347$, respectively. For A0, the critical rewards are $0.013856\pm0.000584$ for sequential training and $0.013672\pm0.000476$ for the bandit control, with a paired difference of $+0.000183\pm0.000798$ that is positive in four of five seeds. These results do not show a general global-reward advantage from Bellman propagation, while its mean effect is favorable in the low-QoS evaluation for both tested variants.

The per-variant CQL-penalty audit gives five-seed critical rewards of $0.014322\pm0.000509$ for A1, $0.014198\pm0.000403$ for A3, $0.013856\pm0.000584$ for A0, $0.013833\pm0.000294$ for A2, and $0.013651\pm0.000435$ for A4. A3 independently selects the same $\alpha=0.1$ used in the controlled main comparison. A2 and A4 select 0.5, but their mean critical rewards remain below A3. For A4, we also vary one weighting constant at a time around the reference $(\lambda,c)=(2,2)$, using $(1,2)$, $(3,2)$, $(2,1)$, and $(2,3)$ under the common-$\alpha=0.1$ five-seed protocol. Across these settings, mean global reward ranges from 0.029194 to 0.029607 and mean critical reward from 0.013661 to 0.013799. The reference gives 0.029425 and 0.013707, respectively, and is not the highest-reward setting in either scope.

\subsection{Behavioral Cloning, Forecast Shuffling, and Matched-Subset Auditing}
\label{subsec:audit}

As an action-imitation sanity check, the logistic behavioral-cloning baseline using A3 features obtains a matched reward of 0.028731 and match ratio of 0.554656 under the same held-out matched-policy protocol. It remains below A3 in both global and critical-state evaluation, indicating that the risk-aware result is not explained by simple action imitation alone.

Because the forecast predicts the same engineered scalar used as reward, we conducted a standalone forecast-shuffle audit to check that the gain is not caused merely by adding reward-correlated feature dimensions. In this diagnostic, the FedPatchTST-derived forecast features were randomly permuted while base telemetry, logged actions, and rewards were left unchanged. The audit is not a second policy-evaluation table and is not directly comparable with Tables~\ref{tab:global} and~\ref{tab:critical}; it only tests whether temporal alignment matters. Within this held-out diagnostic pipeline, shuffling reduced the low-QoS matched reward from 0.028457 to 0.027381 and lowered the matched ratio from 0.625924 to 0.590025, supporting the interpretation that the useful signal comes from temporally aligned prediction rather than feature dimensionality alone.

Table~\ref{tab:matched_bias_audit} is a selection-bias audit, not a replacement for the main performance tables: it summarizes the rows matched by each policy and therefore uses method-specific matched subsets. In particular, the ``Own Crit. R.'' column is computed on each method's own matched subset and is not directly comparable to the critical rewards in Table~\ref{tab:critical}, which follow the main evaluation protocol. Because matched-policy evaluation can compare different subsets of the logged test set, we audit the composition of each matched subset. Table~\ref{tab:matched_bias_audit} shows that match ratios range from 0.573624 to 0.615092, and the critical-state share of the matched subset ranges from 0.303502 to 0.333342. Thus, matched-policy reward should not be interpreted as an unbiased off-policy value estimate. Within this separate matched-subset audit, A3 and A4 are not evaluated only on easier high-QoS rows. Both match larger fractions of QoS-critical samples than A0 and have higher own-subset critical rewards in Table~\ref{tab:matched_bias_audit}. These audit values use method-specific matched subsets and should not be compared directly with the five-seed means in Table~\ref{tab:critical}. The strict intersection of samples matched by all methods contains 69{,}066 rows, or 27.63\% of the test set; because all methods agree with the logger on this intersection, it is useful for common-support auditing but not for ranking policies by reward.

\begin{table}[htbp]
\caption{Matched-subset selection-bias audit. Critical share denotes the fraction of each method's matched subset that belongs to the QoS-critical region; Own Crit. R. is computed on each method-specific matched subset and is not directly comparable to Table~\ref{tab:critical}.}
\label{tab:matched_bias_audit}
\centering
\setlength{\tabcolsep}{3.2pt}
\begin{tabular}{lcccc}
\toprule
\textbf{Method} & \textbf{Matched} & \textbf{MR} & \textbf{Crit. share} & \textbf{Own crit. R.} \\
\midrule
A0 RL-only & 143{,}406 & 0.573624 & 0.303502 & 0.011088 \\
A1 Rolling & 153{,}773 & 0.615092 & 0.304546 & 0.013315 \\
A2 FedPatchTST & 148{,}488 & 0.593952 & 0.307190 & 0.014147 \\
A3 Risk-aware & 146{,}652 & 0.586608 & 0.326971 & 0.014435 \\
A4 Gap-weighted & 148{,}925 & 0.595700 & 0.333342 & \textbf{0.014751} \\
\bottomrule
\end{tabular}
\end{table}

Table~\ref{tab:bootstrap} summarizes the paired five-seed reward differences for the A3 and A4 comparisons used in the scheduling analysis.

\begin{table}[htbp]
\caption{Paired five-seed matched-policy reward differences. Values are mean $\pm$ standard deviation across training seeds.}
\label{tab:bootstrap}
\centering
\setlength{\tabcolsep}{3.5pt}
\begin{tabular}{llcc}
\toprule
\textbf{Scope} & \textbf{Comparison} & \textbf{Difference} & \textbf{Positive} \\
\midrule
Global & A3--A0 & -0.000326$\pm$0.000546 & 2/5 \\
Global & A4--A0 & -0.000426$\pm$0.000624 & 1/5 \\
Critical & A3--A0 & +0.000343$\pm$0.000735 & 3/5 \\
Critical & A4--A0 & -0.000148$\pm$0.000941 & 2/5 \\
Critical & A4--A3 & -0.000491$\pm$0.000767 & 1/5 \\
\bottomrule
\end{tabular}
\end{table}

\section{Discussion}

The corrected results support a conservative interpretation. For RQ1, FedPatchTST improves next-step forecasting over RollingMean after all QoS normalization statistics are restricted to the training partition. Overall MAE is 0.031527 for FedPatchTST and 0.035597 for RollingMean, while the paired trajectory bootstrap gives a RollingMean-minus-FedPatchTST MAE difference of 0.004070 with a 95\% confidence interval of [0.002575, 0.005944]. Local-only PatchTST reaches 0.027906 MAE, and centralized PatchTST reaches 0.017633 on its valid 40-step windows, so the three-client results do not show an accuracy benefit from federated aggregation itself. For RQ2 and RQ3, the five-seed scheduling audit shows sensitivity to RL training initialization. A3 has a higher mean critical reward than A0 and a positive paired difference in three of five seeds, while the dependence-aware critical A3--A0 confidence interval includes zero. A1 is positive against A0 in all five critical-state runs, and A4 does not retain a positive mean effect. Global matched rewards remain close.

The framework should therefore be read as a low-QoS risk-aware scheduling approach rather than a general-purpose reward maximizer. Better forecasts do not improve every scheduling metric, and the shuffle audit indicates that their useful signal depends on temporal alignment. The matched-subset audit further shows that the reported rewards are conservative consistency evidence rather than unbiased deployment values. A4 is used as a diagnostic weighting ablation, while A3 remains the main risk-aware method. The per-variant penalty audit gives the same selected value, $\alpha=0.1$, for A3, while independently tuned A2 and A4 remain below A3 in mean critical reward. The contextual-bandit control gives slightly higher mean global reward for A3, whereas sequential A3 gives a 3.64\% higher mean critical-state reward. Since the paired critical advantage is positive in three of five seeds, we treat the evidence for Bellman propagation as favorable in the low-QoS regime but not conclusive.

\section{Threats to Validity}

The evaluation uses logged offline data. Matched-policy reward avoids unsupported counterfactual claims but evaluates only samples where the learned action agrees with the logger; therefore, it is a conservative logged-action consistency metric, not a full off-policy deployment estimate. The matched-subset audit confirms this limitation: the all-method intersection contains only 69{,}066 of 250{,}000 test rows, and cannot rank policies because all methods agree with the logger there. Stronger fitted Q-evaluation or doubly robust OPE remains future work.

Training-seed variability is evaluated with five RL seeds while the chronological split and sampled rows are held fixed. The main A0--A4 comparison fixes $\alpha=0.1$ across variants, while a separate fairness audit repeats the same validation sweep independently for each variant. Held-out uncertainty is assessed separately with 2{,}000 paired bootstrap replicates that resample complete cluster--slicing--scheduling trajectories. This resampling keeps the rows of each selected trajectory together and avoids an IID assumption at the telemetry-row level. The seed audit captures variation from RL initialization and training order, while the trajectory bootstrap measures uncertainty across the observed trajectory units under the fixed evaluation protocol. Neither analysis covers alternative dataset splits or new network traces. A3 has a positive mean critical-state difference relative to A0, but the paired gain is positive in three of five seeds and its trajectory-bootstrap interval includes zero. The sequential-versus-bandit comparison is also limited to five matched training seeds, so its critical-state advantage is reported as a mean effect rather than a general superiority claim. The matched-policy results remain evidence on the engineered QoS reward rather than deployment-value estimates or standardized SLA-improvement rates.

The forecast predicts the same engineered next-step QoS variable used as reward. It is therefore a past-window risk indicator, not independent look-ahead access to realized reward or proof of long-horizon planning; the forecast-shuffle audit is only an internal temporal-alignment check.

The action space is limited to two logged scheduler modes, so the learned policy is conservative re-ranking among supported configurations rather than full PRB allocation. The main federated experiment has three cluster clients; the 15-client cluster--slice check reduces but does not remove the scale limitation. The RL stage is trained centrally after forecast attachment, and the study does not include secure aggregation, differential privacy, communication-round optimization, or live near-real-time RIC deployment. The A4 forecast-gap weighting rule remains heuristic. Its sensitivity audit varies each weighting constant locally around the reference configuration and should not be interpreted as exhaustive hyperparameter tuning.

\section{Conclusion}

We presented a federated QoS forecasting and conservative offline scheduling framework for dataset-critical low-QoS RAN slice management. With training-only normalization, FedPatchTST reduces overall MAE from 0.035597 for RollingMean to 0.031527, with a positive paired trajectory-bootstrap difference at the 95\% level. Local-only PatchTST is more accurate than FedPatchTST, and centralized PatchTST gives the lowest error on its valid 40-step windows. Across five RL seeds, global reward differences remain small. A3 has a higher mean critical matched reward than A0, with positive paired gain in three of five seeds, although its trajectory-bootstrap interval includes zero. A1 is positive in all five critical-state runs, while A4 does not retain a positive mean effect. These results concern the engineered next-step QoS reward under logged-action evaluation and do not represent standardized SLA gains or deployment-value estimates.

\bibliographystyle{IEEEtran}
\bibliography{references}

\end{document}